\pdfoutput=1
\documentclass[10pt,twocolumn,aps,pra,superscriptaddress,nofootinbib,floatfix]{revtex4-2}

\usepackage[utf8]{inputenc}
\usepackage{amsmath,amssymb,amsfonts,bm,mathtools}
\usepackage{graphicx}
\usepackage{booktabs}
\usepackage{array}
\usepackage{xcolor}
\usepackage[colorlinks=true,bookmarks=false,allcolors=blue]{hyperref} 

\newcommand{\Tr}{\mathrm{Tr}}
\newcommand{\Pcond}{P_{\mathrm{cond}}}
\newcommand{\Pstar}{P^*_{\mathrm{cond}}}
\newcommand{\PHpost}{P_{\mathrm{cond}}^{\mathrm{H}}}
\newcommand{\etamax}{\eta_{\max}}
\newcommand{\etaop}{\eta_{\mathrm{op}}}

\begin{document}

\title{Readout-aware quantum state discrimination with passive photonic devices}

\author{Mengfan Jiang}
\thanks{These authors contributed equally to this work.}
\author{Abhinav Sinha}
\thanks{These authors contributed equally to this work.}
\author{Lin Deng}
\author{Kai Wang}
\email{k.wang@mcgill.ca}
\affiliation{Department of Physics, McGill University, 3600 rue University, Montreal, QC, H3A 2T8, Canada}

\date{\today}

\begin{abstract}

Passive photonic devices such as metasurfaces offer compact implementations of quantum measurements, but optical loss and inaccessible outputs are unavoidable. For quantum state discrimination using lossy devices, the performance is described by an accuracy--rate curve rather than a single number. We develop a framework for designing passive photonic devices under their optimal classical readout for single-photon state discrimination. We determine the optimal state assignments and click-acceptance probabilities for each candidate optical response and use the resulting discrimination performance to guide device optimization. At each conclusive rate, we benchmark the conditional success probability against the quantum limit and against a fixed Helstrom measurement followed by optimal classical post-selection. We show that accepting clicks in order of confidence gives each fixed device a continuous curve of optimal conditional accuracy up to its maximum conclusive rate. We illustrate the framework numerically with inverse-designed dielectric metasurfaces that discriminate nonorthogonal polarization states using only the transmitted diffraction orders. Two- and three-state examples show how the intended range of rates changes the optimal geometry, and that the room for improvement over a post-selected minimum-error measurement is set by the input ensemble. The framework applies to any passive linear device characterized by its port responses, giving a common basis for comparing devices with different losses and for choosing the operating point after fabrication.

\end{abstract}

\maketitle

\section{Introduction}

Passive photonic devices offer compact ways to implement single-photon quantum measurements, from nanostructured metasurfaces~\cite{yu2014flat,chang2018optical,kuznetsov2024roadmap} to integrated waveguide circuits~\cite{feng2025higher,yan2026single}. A metasurface directs light into diffraction orders with engineered polarization responses~\cite{lung2024robust}, whereas a waveguide circuit uses couplers and phase shifters to distribute light among output waveguides. In both cases, the optical transformation maps the input state to probabilities of detection at different outputs. Together with photon counting, it implements a generalized quantum measurement~\cite{tischler2018quantum}. In practice, however, some photons are absorbed or leave through uncollected outputs. The design problem is therefore to choose the device parameters together with the classical decision rule that interprets the accessible detector clicks, while accounting for photons that produce no click.

How this loss affects the measurement depends on the task. In discrete-variable quantum state tomography, the goal is to reconstruct a density matrix from many identically prepared copies~\cite{james2001measurement,wang2018quantum}. Loss that reduces the probability of every detected outcome by the same factor lowers the sample size without changing the normalized statistics, so the same statistical precision can be recovered by collecting more data. Quantum state discrimination instead aims to identify which member of a known ensemble was prepared on an individual trial~\cite{helstrom1969quantum,helstrom1976quantum,chefles2000quantum,barnett2009quantum,bae2015quantum}. When no-click events are treated as inconclusive, losing a photon leaves that particular trial without a decision. Measuring another independently prepared photon does not recover the missing identification. For applications involving individual inputs, including quantum communication and cryptography~\cite{gisin2002quantum}, the probability of reaching a conclusive decision is therefore part of the measurement performance itself.

Allowing inconclusive outcomes also provides a way to improve the reliability of the decisions that are retained. Nonorthogonal states cannot be perfectly distinguished in every trial. Minimum-error discrimination always assigns a state and minimizes the average error probability~\cite{helstrom1976quantum,qiu2010minimum}, whereas unambiguous and maximum-confidence discrimination permit inconclusive outcomes to obtain more reliable identifications~\cite{ivanovic1987differentiate,dieks1988overlap,peres1988how,croke2006maximum,lee2022maximum}. More generally, allowing inconclusive outcomes leads to a trade-off between the conclusive rate $\eta$, the fraction of input photons that produce an accepted decision, and the conditional success probability $\Pcond$, the fraction of these decisions that are correct~\cite{chefles1998Strategies,zhang1999general,fiurasek2003optimal,eldar2003designing,bagan2012optimal,herzog2012optimal}. Optical implementations have used controlled filtering and auxiliary output modes for discrimination~\cite{huttner1996unambiguous,goel2023simultaneously} and explored intermediate accuracy--efficiency trade-offs~\cite{gomez2022experimental,melo2023experimental}. In the devices considered here, both photons that produce no click and deliberately rejected clicks contribute to inconclusive outcomes. Evaluating discrimination performance therefore requires specifying the conclusive rate at which a given accuracy is achieved.

In this work, we develop a loss-aware framework for designing passive photonic devices under their optimal classical readout (readout-aware design) for single-photon state discrimination. We design the device under its optimal readout: for each candidate geometry the best decision rule is computed exactly, and the resulting accuracy--rate curve is the design objective. From the viewpoint of inverse design, this is an instance of end-to-end optical optimization~\cite{sitzmann2018end,lin2021end,tseng2021neural,roques2025metaoptic} in which the back end is an exact decision rule and the figure of merit is an entire operating curve rather than a single number. We combine existing decision rules and quantum limits into a design and evaluation method for lossy passive devices, in which a device is characterized by its full accuracy--rate curve and judged against the quantum limit at each rate. We consider linear optical transformations followed by photon counting at a specified set of outputs. At each conclusive rate, we compare the achievable conditional success probability with the quantum limit over all measurements on the input ensemble. We also compare with a fixed lossless minimum-error (Helstrom) measurement followed by optimal classical post-selection. This second reference gives the highest accuracy attainable at the same rate by selectively retaining outcomes of that particular measurement. Applying established decision rules~\cite{combes2015cost,franc2023optimal}, we assign each detected output to the input state most likely to have produced it. Several outputs may receive the same state label, while their clicks can be accepted with different probabilities. We retain clicks from the most reliable outputs first, accepting a chosen fraction from the next output when an intermediate conclusive rate is required. For a fixed device and input ensemble, this rule gives the highest $\Pcond$ at each rate up to $\etamax$, the rate reached when all accessible clicks are accepted. We recalculate the optimal readout for each candidate optical response and use the resulting curve to evaluate the device at the intended rate or over a specified range of rates. Once the port responses have been measured, the readout can be recalibrated to select an operating point within the accessible range.

We use single-photon polarization discrimination with metasurfaces as an illustration of this framework. Within the broader development of quantum meta-optics~\cite{solntsev2021metasurfaces,wang2022metasurfaces,ding2023advances,zhang2024quantum,roques2025metaoptic}, metasurfaces have been used for two-photon interferometry~\cite{georgi2019metasurface}, quantum-state characterization in polarization~\cite{wang2018quantum,an2024efficient,ren2024error,dicolandrea2026single} and spatial degrees of freedom~\cite{wang2023characterization,niu2025can}, and classical and quantum polarimetry~\cite{lung2024robust}. Related schemes have also been proposed for metasurface-assisted ghost discrimination of polarization objects~\cite{vega2021metasurface}. In our implementation, a single film directs light into several diffraction orders with different polarization responses. We collect only the transmitted orders that emerge from the flat substrate into air. Reflection, total internal reflection at the substrate exit face, and absorption in the film therefore contribute to the no-click probability.

We numerically inverse-design free-form dielectric metasurfaces for two- and three-state polarization ensembles. Building on topology and shape optimization methods~\cite{lin2019topology,dainese2024shape}, we impose minimum feature sizes on the metasurface geometry and evaluate each candidate design at its nominal geometry and under two prescribed etch biases, recalculating the optimal readout for each geometry. We take two equally likely nonorthogonal states as the main example, because the quantum limit is known in closed form and the role of each diffraction order can be read directly from its click statistics. On one device and at one rate, accepting clicks according to the confidence of their port gives higher accuracy than discarding clicks uniformly. Designs optimized for different ranges of rates have different geometries: reaching higher rates requires collecting more photons, at the cost of accuracy in the range shared with a lower-rate design. Three-state examples show how the ensemble sets the available gain. For an asymmetric ensemble several orders can support the same state, whereas for the symmetric trine the post-selected Helstrom reference already coincides with the quantum limit. These results show how the input ensemble and the intended range of conclusive rates determine what can be gained by readout-aware design of a passive photonic device.

\begin{figure*}[t!]
    \centering
    \includegraphics[width=\textwidth]{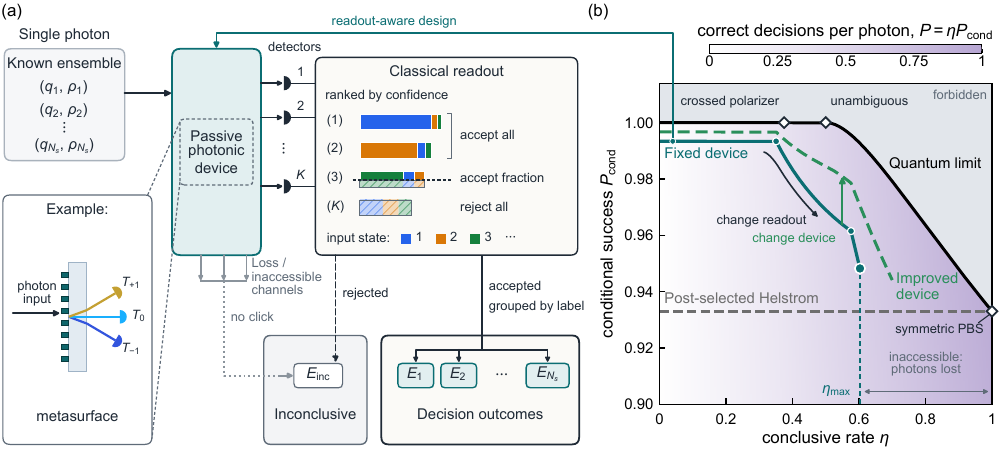}
    \caption{Readout-aware design of a passive photonic device for single-photon state discrimination.
(a) For an input ensemble $\{q_n,\rho_n\}_{n=1}^{N_s}$, the device defines $K$ detector click operators $F_k=J_k^\dagger J_k$ and a no-click operator $F_{\mathrm{nc}}=I-\sum_k F_k$. The readout assigns each detector its most likely input state $\ell_k$ and accepts clicks in decreasing order of confidence $c_k$ down to a cutoff (dashed line) set by the target conclusive rate $\eta$; bar segments represent input-state contributions, with rejected fractions hatched below the cutoff. Accepted clicks with the same label form a decision outcome $E_n=\sum_{k:\,\ell_k=n}x_k F_k$. Rejected clicks, $\sum_k(1-x_k)F_k$, and no-click events form $E_{\mathrm{inc}}$. The resulting operating curve $\Pcond(\eta)$ in (b) feeds back to guide the geometry optimization (top arrow). The inset zooms into the metasurface example collecting $T_0$ and $T_{\pm1}$ [Figs.~\ref{fig:device_design} and~\ref{fig:example}].
(b) Conditional success probability versus conclusive rate for two equally likely pure states of amplitude overlap $s=0.5$. The quantum limit $\Pstar$ (solid black) and the post-selected Helstrom reference $\PHpost$ (dashed gray) benchmark the schematic device curves. Open diamonds mark three optical landmarks for the $\pm30^\circ$ pair: a polarizer crossed with $|\psi_2\rangle$ ($\eta=0.375$, $\Pcond=1$), the optimal unambiguous measurement ($\eta=0.5$, $\Pcond=1$), and a polarizing beam splitter (PBS) at the symmetric orientation ($\eta=1$, $\Pcond=0.933$). For a fixed device (solid teal), each dot marks full acceptance of one more port. Varying the fraction accepted from the next port traces the curve between dots up to $\etamax$ (vertical dashed line); rates to the right are inaccessible because photons are lost. The dashed green curve illustrates how redesigning the device can improve accuracy over a target range. Background color gives the probability of a correct decision per incident photon, $P=\eta\Pcond$. Solid gray shading marks the forbidden region above the quantum limit.}
    \label{fig:concept}
\end{figure*}

\section{Receiver model and benchmarks}
\label{sec:framework}

In single-photon quantum state discrimination, we seek to identify which member of a known ensemble was prepared on a given trial. For nonorthogonal states, allowing some trials to remain inconclusive can improve the reliability of the reported assignments. In a time-slotted optical link, for example, each polarization state may encode a different symbol. An incorrect identification substitutes one symbol for another, whereas an inconclusive result leaves an erasure at a known position in the received sequence. The operating point depends on how many erasures the link can tolerate and what error rate is acceptable among the reported symbols. We therefore evaluate discrimination at a prescribed conclusive rate $\eta$, the fraction of incident photons for which a state is reported. The quantity to maximize at that rate is the conditional success probability $\Pcond$, the fraction of reported assignments that are correct. Their product $P=\eta\Pcond$ gives the probability of a correct identification per incident photon.

In a passive photonic device with absorption or incomplete collection, some incident photons never reach a detector [Fig.~\ref{fig:concept}(a)]. When a state is reported only upon detection, this optical loss sets a maximum conclusive rate $\etamax$ below unity. The classical readout provides further control over which detected photons contribute to a decision. In the metasurface example, clicks in two diffraction orders may both favor the same input polarization, but with different confidence. The readout can assign both orders to the same state label while retaining a different fraction of clicks from each. Uniformly discarding clicks reduces $\eta$ and preserves their relative contributions. Preferentially retaining the more reliable order can improve $\Pcond$ at the same $\eta$.

For a given input ensemble and set of collected ports, we thus characterize a fixed device by the highest $\Pcond$ its readout can achieve at each $0<\eta\leq\etamax$ [Fig.~\ref{fig:concept}(b)]. This curve specifies both the range of attainable decision rates and the reliability of the assignments throughout that range. A change in geometry alters the distribution of clicks across the ports and can change which input state a given port most strongly favors. We therefore design the device under its optimal classical readout by computing the optimal port assignments and acceptance probabilities for each candidate geometry. The resulting accuracy at a target rate or over a specified interval supplies the objective for the optical optimization [Fig.~\ref{fig:concept}(a), top arrow].

\subsection{Click probabilities of a passive photonic device}

The optical response relevant to discrimination is specified by the conditional probability $p(k|n)$ of a click at monitored port $k$ given input state $\rho_n$. We consider an ensemble of $N_s$ states with known preparation probabilities $q_n>0$ and $\sum_{n=1}^{N_s}q_n=1$. The states describe single-photon polarizations in our metasurface implementation, although the formulation applies to any finite-dimensional input space. Let $J_k$ denote the flux-normalized transfer matrix from the input modes to the $k$th of $K$ monitored ports. For a pure input $|\psi\rangle$, the probability of detection at that port is the squared norm of the output amplitude, $\langle\psi|J_k^\dagger J_k|\psi\rangle$. For a general input state $\rho_n$, this gives
\begin{equation}
    F_k=J_k^\dagger J_k\succeq 0,\qquad
    p(k|n)=\Tr(F_k\rho_n).
    \label{eq:povm_element}
\end{equation}
Here $F_k$ is the click operator for port $k$. We assume unit detector efficiency, with finite efficiencies incorporated into $J_k$ when required.

The relative contributions of the input states to the clicks at port $k$ also depend on their preparation probabilities. The joint probability of preparing state $n$ and detecting the photon at port $k$ is $p_{kn}=q_n p(k|n)=q_n\Tr(F_k\rho_n)$. Averaging the click probability over the ensemble gives $p_k=\sum_n p_{kn}=\Tr(F_k\bar{\rho})$, where
\begin{equation}
    \bar{\rho}=\sum_{n=1}^{N_s}q_n\rho_n
    \label{eq:ensemble}
\end{equation}
is the average input state. Absorption and scattering into unmonitored outputs prevent some photons from reaching a detector. Passivity ensures $\sum_kF_k\preceq I$, and the probability of no click for input $\rho$ is $\Tr(F_{\mathrm{nc}}\rho)$, with
\begin{equation}
    F_{\mathrm{nc}}=I-\sum_{k=1}^{K}F_k\succeq 0.
    \label{eq:fnc}
\end{equation}
Although this probability can carry information about the input state~\cite{barnett2009quantum,bae2015quantum}, we treat no-click events as inconclusive. Accepting every accessible click therefore sets the maximum conclusive rate of the device, $\etamax=\sum_{k=1}^{K}p_k=1-\Tr(F_{\mathrm{nc}}\bar{\rho})$.

\subsection{Optimal readout for a fixed device}

For a fixed optical response, the classical readout assigns a state label to each detector and specifies the probability of accepting a click from that detector. The optimal label follows from the posterior probability $p_{kn}/p_k$ that the source prepared state $n$ given a click at port $k$. Since acceptance depends only on the detected port, it leaves this posterior probability unchanged. For each port with $p_k>0$, the optimal label $\ell_k$, the joint probability $g_k$ of a click and a correct assignment, and the corresponding posterior confidence $c_k$ are
\begin{equation}
    \ell_k\in\arg\max_n p_{kn},\qquad
    g_k=\max_n p_{kn},\qquad
    c_k=\frac{g_k}{p_k}.
    \label{eq:order_stats}
\end{equation}

Let $x_k\in[0,1]$ be the probability of accepting a click from port $k$ and reporting $\ell_k$. A rejected click leaves the trial inconclusive. For input $n$, a decision is reported with probability $\sum_k x_k p(k|n)$. Port-dependent acceptance can therefore affect the input states differently, according to their distributions over the monitored ports. Averaging over the ensemble gives
\begin{equation}
    \eta=\sum_k x_kp_k,\qquad P=\sum_k x_kp_kc_k.
    \label{eq:eta_P}
\end{equation}
Thus, increasing acceptance at port $k$ adds $c_k$ correct decisions on average per additional accepted click. At fixed $\eta>0$, maximizing $\Pcond=P/\eta$ is equivalent to maximizing $P$. The optimal acceptance probabilities follow from the linear program
\begin{equation}
    \begin{aligned}
    P_{\max}(\eta)={}&\max_{x\in[0,1]^K}\ \sum_{k=1}^{K}x_kg_k\\
    &\text{subject to}\quad \sum_{k=1}^{K}x_kp_k=\eta,
    \qquad 0<\eta\leq\etamax .
    \end{aligned}
    \label{eq:knapsack_lp}
\end{equation}
The optimum thus accepts clicks in order of decreasing posterior confidence~\cite{combes2015cost,franc2023optimal}. Appendix~\ref{app:knapsack} gives the proof. We order the ports with $p_k>0$ by decreasing $c_k$, with arbitrary ordering among ports of equal confidence. Accepting all clicks from the first $b$ ports gives the cumulative rate $\eta_b=\sum_{j=1}^{b}p_{(j)}$, with $\eta_0=0$. For a target rate $\eta_{b-1}<\eta\leq\eta_b$, one optimal rule is
\begin{equation}
    x^*_{(j)}(\eta)=
    \begin{cases}
        1, & j<b,\\[2pt]
        (\eta-\eta_{b-1})/p_{(b)}, & j=b,\\[2pt]
        0, & j>b.
    \end{cases}
    \label{eq:greedy_x}
\end{equation}

The dots on the solid device curve in Fig.~\ref{fig:concept}(b) mark these cumulative rates. Between adjacent dots, only the fraction of clicks accepted from the \emph{boundary detector} $(b)$ varies. Adjusting this fraction continuously changes the operating point along $\Pcond(\eta)=P_{\max}(\eta)/\eta$ with the optics held fixed. The background color gives the probability of a correct decision per incident photon, $P=\eta\Pcond$. The dashed device curve illustrates how a different geometry can improve the accuracy over a target range of $\eta$. After fabrication, the optimal readout can be recalculated from the characterized port responses and the known input priors.

\subsection{Benchmarks at a fixed conclusive rate}

To compare devices with different sets of optical outputs, we describe their measurements in terms of the reported state labels. Accepted clicks from all ports assigned to state $n$ contribute to the same decision outcome [Fig.~\ref{fig:concept}(a)]. The inconclusive outcome includes both photons that produce no click and detector clicks rejected by the readout. The corresponding measurement operators are
\begin{equation}
    \begin{aligned}
        E_n &= \sum_{k:\,\ell_k=n} x_k F_k,\\
        E_{\mathrm{inc}} &= F_{\mathrm{nc}}
                            +\sum_{k=1}^{K}(1-x_k)F_k .
    \end{aligned}
    \label{eq:measurement}
\end{equation}
They satisfy $\sum_{n=1}^{N_s}E_n+E_{\mathrm{inc}}=I$. The conclusive rate is $\eta=\sum_n\Tr(E_n\bar{\rho})$, while the joint probability of reporting the correct state is $P=\sum_n q_n\Tr(E_n\rho_n)$. The conditional success probability is therefore
\begin{equation}
    \Pcond=\frac{P}{\eta}
          =\frac{1}{\eta}\sum_{n=1}^{N_s}q_n\Tr(E_n\rho_n),
    \qquad \eta>0.
    \label{eq:pcond_def}
\end{equation}
In discrimination at a fixed rate of inconclusive outcomes~\cite{bagan2012optimal,herzog2012optimal,gomez2022experimental,melo2023experimental}, $1-\Pcond$ is the conditional error probability~\cite{chefles1998Strategies,fiurasek2003optimal}. Equivalently, $\Pcond$ is the posterior confidence in the reported state averaged over accepted clicks~\cite{croke2006maximum}. In classical decision theory, $\eta$ and $\Pcond$ correspond to coverage and selective accuracy, respectively~\cite{combes2015cost,franc2023optimal}.

The first benchmark quantifies the accuracy available from post-selection of a measurement designed to identify every input. We start with a fixed lossless minimum-error (Helstrom) measurement $\{E_n^{\mathrm H}\}_{n=1}^{N_s}$, which attains the maximum success probability $P_H$ at $\eta=1$ and satisfies $\sum_n E_n^{\mathrm H}=I$~\cite{helstrom1976quantum}. Retaining the same fraction $\eta$ of clicks at every output is equivalent to uniform attenuation. The inconclusive operator is then $E_{\mathrm{inc}}=(1-\eta)I$, so the rejection probability is independent of the input state. Correct and incorrect assignments are retained in the same proportion, giving $P=\eta P_H$ and $\Pcond=P_H$.

The Helstrom outcomes can, however, differ in how reliably they identify the input. The probability of outcome $n$ is $p_n^{\mathrm H}=\Tr(E_n^{\mathrm H}\bar{\rho})$, and its joint probability with preparation $n$ is $g_n^{\mathrm H}=q_n\Tr(E_n^{\mathrm H}\rho_n)$. Assigning each outcome its own acceptance probability allows the readout to favor the more reliable identifications at the same conclusive rate. Applying the optimal acceptance rule~\cite{combes2015cost,franc2023optimal} gives the post-selected Helstrom reference
\begin{equation}
    \begin{aligned}
    \eta\,\PHpost(\eta)={}&\max_{x\in[0,1]^{N_s}}\ \sum_{n=1}^{N_s}x_ng_n^{\mathrm H}\\
    &\text{subject to}\quad \sum_{n=1}^{N_s}x_np_n^{\mathrm H}=\eta .
    \end{aligned}
    \label{eq:phpost_def}
\end{equation}
Equation~\eqref{eq:greedy_x} evaluates this reference using $c_n^{\mathrm H}=g_n^{\mathrm H}/p_n^{\mathrm H}$ for each outcome with $p_n^{\mathrm H}>0$. In the equal-prior two-state example of Fig.~\ref{fig:concept}(b), both Helstrom outcomes have the same confidence $P_H$. Any choice of accepted clicks based on the outcome then gives $\PHpost(\eta)=P_H$, accounting for the horizontal reference line. More generally, a device operating above $\PHpost(\eta)$ achieves higher accuracy than the fixed Helstrom measurement with its optimal readout at the same conclusive rate. A device may also fall below the reference as lower-confidence ports are included near $\etamax$.

For the second benchmark, we allow the optical measurement itself to vary. At a prescribed $\eta$, a fraction $1-\eta$ of all inputs can be left inconclusive. For nonorthogonal states, the attainable accuracy depends on how much of the ambiguity between preparations the measurement can assign to that inconclusive outcome. The quantum limit $\Pstar(\eta)$ is the highest conditional success probability compatible with the required rate, optimized over all measurements on the input ensemble. In terms of the decision operators, this amounts to choosing positive $E_n$ and an inconclusive operator $E_{\mathrm{inc}}=I-\sum_n E_n\succeq0$ to solve the semidefinite program~\cite{bagan2012optimal,herzog2012optimal}
\begin{equation}
    \begin{aligned}
    \eta\,\Pstar(\eta)={}&\max_{\{E_n\succeq0\}}\ \sum_{n=1}^{N_s}q_n\Tr(E_n\rho_n)\\
    &\text{subject to}\quad \sum_n E_n\preceq I,\;
                   \sum_n\Tr(E_n\bar{\rho})=\eta .
    \end{aligned}
    \label{eq:sdp}
\end{equation}
For two equally likely pure states of amplitude overlap $s=|\langle\psi_1|\psi_2\rangle|$, a measurement can reserve its conclusive outcomes for events that identify the preparation without error up to a rate $\eta=1-s$~\cite{ivanovic1987differentiate,dieks1988overlap,peres1988how}. For the pair with $s=0.5$ in Fig.~\ref{fig:concept}(b), this gives a plateau at $\Pstar=1$ up to $\eta=0.5$. Requiring decisions on a larger fraction of inputs makes some incorrect assignments unavoidable. At $\eta=1$, every trial must receive a label, and both benchmarks recover $P_H$. Three textbook optical elements provide concrete landmarks for the $\pm 30^\circ$ linear polarization pair in Fig.~\ref{fig:concept}(b): a polarizing beam splitter (PBS) at the symmetric orientation reaches the minimum-error endpoint ($\eta=1$, $\Pcond=0.933$), a polarizer crossed with $|\psi_2\rangle$ transmits $|\psi_1\rangle$ with probability $0.75$ while blocking $|\psi_2\rangle$ completely ($\eta=0.375$, $\Pcond=1$), and an optimal unambiguous measurement sits at the corner of the unit-accuracy plateau ($\eta=0.5$, $\Pcond=1$). More generally, any accuracy achievable at a given rate can be maintained at a lower rate by uniformly discarding conclusive outcomes. The quantum limit therefore increases or remains constant as $\eta$ decreases, approaching the highest achievable confidence for an individual state as $\eta\to0^+$~\cite{croke2006maximum}. The shaded gray region above the limit in Fig.~\ref{fig:concept}(b) is inaccessible to any measurement. Appendix~\ref{app:sdp} gives the dual program and the analytical two-state solution. Supplementary Fig.~S1 shows both benchmarks for all ensembles considered here.

The trade-off also has a direct geometric picture in the plane of conclusive rate $\eta$ and joint success probability $P=\eta\Pcond$ (Fig.~\ref{fig:joint_success}). Because any convex combination of two feasible measurements is itself a valid measurement that averages both $\eta$ and $P$, the quantum limit $P^*(\eta)=\eta\Pstar(\eta)$ is a concave curve. Any fixed device traces a concave polygon beneath it, with one vertex per active port and segment slopes equal to the port confidences (Appendix~\ref{app:knapsack}). Maximum-confidence, unambiguous (when attainable), and minimum-error discrimination correspond to the initial slope, the unit-slope linear segment, and the endpoint at $\eta=1$ of the quantum curve, respectively. Designing the device under its optimal readout amounts to pushing this polygon toward the quantum curve over the range of rates of interest.

We use the conditional success probability achieved with the optimal readout to evaluate each candidate geometry at a target conclusive rate or over a specified range of rates. Comparison with $\PHpost(\eta)$ identifies the gain over post-selection of a fixed minimum-error measurement, while comparison with $\Pstar(\eta)$ gives the remaining gap to the quantum limit. We next apply this framework to single-photon polarization discrimination with a metasurface for which only the collected transmission orders contribute to a decision.

\section{Metasurface implementation and readout-aware design}
\label{sec:implementation}

\begin{figure*}[t!]
    \centering
    \includegraphics[width=\textwidth]{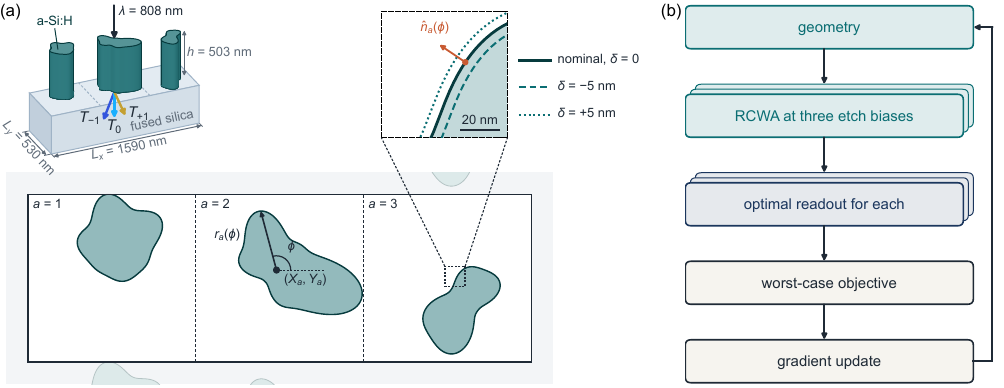}
    \caption{Metasurface geometry and readout-aware optimization. The example is Design~I, simulated for two equally likely pure polarization states of amplitude overlap $s=0.5$ with $T_0$ and $T_{\pm1}$ collected.
    (a) Three independently shaped $\mathrm{a\text{-}Si:H}$ meta-atoms of common height $h=503\,\mathrm{nm}$ on fused silica, illuminated from air at normal incidence ($\lambda=808\,\mathrm{nm}$). The top view shows the $1590\times530\,\mathrm{nm}^2$ unit cell to scale, with periodic neighbors in pale shading. The center $(X_a,Y_a)$ and radius $r_a(\phi)$ at polar angle $\phi$ specify the in-plane geometry of meta-atom $a$ ($a=1,2,3$); with boundary harmonics through $m=6$ and the common height, the cell has 46 design parameters. The inset enlarges the nominal boundary contour $\boldsymbol{\gamma}_a(\phi)$ and contours displaced by $\delta=\pm5\,\mathrm{nm}$ along the outward normal $\hat{n}_a(\phi)$.
    (b) For each candidate geometry, the simulated port responses at each etch bias $\delta$ determine the optimal readout and the curve $\Pcond^{(\delta)}(\eta)$. Adjoint gradients of the worst-case design objective across the three biases guide the L-BFGS-B update of the nominal geometry.}
    \label{fig:device_design}
\end{figure*}

We apply the framework of Sec.~\ref{sec:framework} to single-photon polarization discrimination using a single-layer dielectric metasurface at $\lambda=808\,\mathrm{nm}$ [Figs.~\ref{fig:concept}(a) and~\ref{fig:device_design}(a)]. Each collected diffraction order is monitored by a single-photon detector. The total probability of detection in these orders sets the maximum conclusive rate $\etamax$, while the relative contributions of the input states to each order determine the confidence of its assigned label. A highly selective order can supply all conclusive decisions only up to its own click probability. The accuracy at higher rates also depends on the polarization responses of the other collected orders. We therefore design the unit cell for the range of conclusive rates at which it will operate.

\begin{figure*}[t!]
    \centering
    \includegraphics[width=\textwidth]{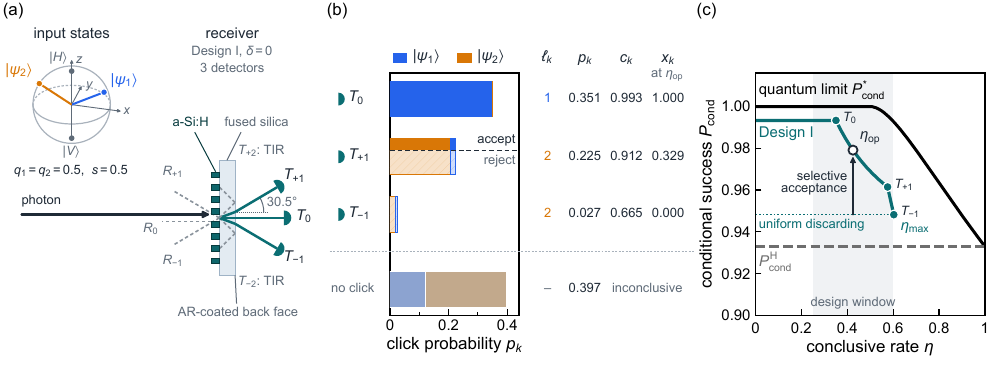}
    \caption{Polarization discrimination with the three collected transmission orders of Design~I (nominal simulated geometry, $\delta=0$, $h=503\,\mathrm{nm}$).
    (a) Two equally likely input states $|\psi_{1,2}\rangle=\cos 30^\circ|H\rangle\pm\sin 30^\circ|V\rangle$ of overlap $s=0.5$ on the Bloch sphere ($|H\rangle$ and $|V\rangle$ at the $\pm z$ poles), and the corresponding collection geometry. The reflected orders and the totally internally reflected $T_{\pm2}$ orders are shown in gray.
    (b) Detector click statistics ordered by confidence. Each stacked bar shows the ensemble click probability $p_k$ partitioned into the joint contributions $p_{kn}=q_n\Tr(F_k\rho_n)$ of the two input states (colors matching the Bloch sphere), with the assigned state $\ell_k$ on the left so its fractional width gives the confidence $c_k$. At $\etaop=0.425$, the dashed cutoff line accepts all $T_0$ clicks (state~1), accepts approximately one-third of $T_{+1}$ clicks (state~2, solid above and hatched below the cutoff), and rejects all $T_{-1}$ clicks. Rejected clicks and photons lost to absorption or uncollected orders give inconclusive results.
    (c) Nominal $\Pcond(\eta)$ (solid teal), quantum limit $\Pstar(\eta)$ (solid black), and post-selected Helstrom reference $\PHpost$ (dashed gray). Filled circles mark the cumulative rates obtained by accepting whole orders in decreasing order of confidence. The open circle marks $\etaop=0.425$, the midpoint of the shaded design interval $[0.25,0.60]$. The dotted horizontal line at $0.948$ marks uniform discarding from $\etamax$, and the vertical arrow at $\etaop$ marks the increase to $0.979$ from selective acceptance.}
    \label{fig:example}
\end{figure*}

We model a normally incident photon in the $\{|H\rangle,|V\rangle\}$ basis illuminating an array of hydrogenated amorphous silicon ($\mathrm{a\text{-}Si:H}$, $\tilde n=n+i\kappa=3.65+0.005i$) on fused silica ($n_{\mathrm{SiO_2}}=1.4532$). We collect transmitted orders in air beyond the flat, antireflection-coated exit face of the substrate [Fig.~\ref{fig:example}(a)]. The incident beam and the collected light are thus on opposite sides of the sample, avoiding beam-splitter losses in the illumination path. A transmitted order contributes to a decision only if it also propagates beyond the exit face. At normal incidence, an order of index $j$ along $x$ satisfies $n\sin\theta_j=j\lambda/L_x$ in a medium of refractive index $n$. Thus an order can propagate in silica yet undergo total internal reflection at the silica--air interface. The period $L_y=530\,\mathrm{nm}$ is smaller than $\lambda/n_{\mathrm{SiO_2}}$, so all propagating orders lie in the $x$--$z$ plane.

For the two-state designs, the period $L_x=1590\,\mathrm{nm}$ supports eight propagating orders at the patterned layer, comprising $R_0,R_{\pm1}$ in air and $T_0,T_{\pm1},T_{\pm2}$ in silica. The $T_0$ order exits at normal incidence, and $T_{\pm1}$ refract from $\pm20.5^\circ$ in silica to $\pm30.5^\circ$ in air. The reflected orders lie at $0^\circ$ and $\pm30.5^\circ$. The $T_{\pm2}$ orders propagate at $\pm44.4^\circ$ in silica and are totally internally reflected, leaving three accessible transmission ports. For the three-state designs, increasing $L_x$ to $2120\,\mathrm{nm}$ brings $T_{\pm2}$ within the range of orders that exit the substrate. The patterned layer now supports twelve propagating orders, of which we collect five in transmission. The $T_0$, $T_{\pm1}$, and $T_{\pm2}$ orders exit into air at $0^\circ$, $\pm22.4^\circ$, and $\pm49.7^\circ$, respectively. The $T_{\pm3}$ orders undergo total internal reflection. In both geometries, reflection, total internal reflection, and film absorption contribute to the no-click probability, and $\eta$ is normalized per incident photon. Alternative collection geometries are compared in Supplementary Material Sec.~S6.

At fixed wavelength and collection geometry, the period determines which orders are accessible. We control their polarization responses by varying the shapes and positions of the meta-atoms within the unit cell [Fig.~\ref{fig:device_design}(a)]. The two periods accommodate three and four $530\times530\,\mathrm{nm}^2$ sub-cells, respectively, each containing one meta-atom with an independently variable center $(X_a,Y_a)$ and radial profile
\begin{equation}
    r_a(\phi)=r_{a,0}+\sum_{m=1}^{M}
    \bigl[u_{a,m}\cos(m\phi)+v_{a,m}\sin(m\phi)\bigr].
    \label{eq:radial_profile}
\end{equation}
We increase the boundary Fourier order up to $M=6$. At this order, the center coordinates, mean radius, and boundary coefficients give 15 in-plane parameters per meta-atom. Including the common height $h\in[300,900]\,\mathrm{nm}$ gives 46 design parameters for the three-atom cell and 61 for the four-atom cell. Smooth geometric penalties impose minimum pillar widths, gaps between neighboring meta-atoms, and radii of curvature (Supplementary Material Sec.~S4 and Fig.~S2).

From the viewpoint of inverse design, this is an end-to-end optimization~\cite{sitzmann2018end,lin2021end,tseng2021neural,roques2025metaoptic} in which the back end is a decision rule solved exactly for every candidate geometry. The figure of merit is not a single number but an operating curve $\Pcond(\eta)$: one fabricated metasurface spans a range of accuracy--rate trade-offs through its readout, and the design objective is a functional of that curve chosen according to how the device will be used. For each candidate geometry, we compute the flux-normalized Jones transfer matrices $J_k$ of the collected orders and their adjoint sensitivities using rigorous coupled-wave analysis (RCWA)~\cite{moharam1981rigorous,chateau1994algorithm,lee2004rigorous,li1997new,lin2019topology,dainese2024shape}. The corresponding click operators $F_k=J_k^\dagger J_k$ determine the optimal state assignments, port confidences, and acceptance probabilities through Eqs.~\eqref{eq:order_stats} and~\eqref{eq:greedy_x}. We use the resulting curve $\Pcond(\eta)$ to evaluate geometries according to the intended operating conditions [Fig.~\ref{fig:device_design}(b)]. For operation at a single conclusive rate, we maximize $\Pcond(\eta_0)$. For operation over a range of rates, we either maximize the mean $\Pcond(\eta)$ over the target interval or minimize the largest deficit $\Pstar(\eta)-\Pcond(\eta)$ in that interval. The former rewards accuracy averaged over the operating range, while the latter gives priority to the rate at which the device falls furthest below the quantum limit.

Because the optimal readout at each fixed $\eta$ solves the linear program in Eq.~\eqref{eq:knapsack_lp} with dual multiplier equal to the boundary-port confidence $c_{(b)}$ (Appendix~\ref{app:knapsack}), the envelope theorem gives the exact sensitivity of $P_{\max}(\eta)=\eta\Pcond(\eta)$ at the current optimal readout without differentiating through the sorting or $\arg\max$ operations. For $0<\eta<\etamax$,
\begin{equation}
    \mathrm{d}P_{\max}(\eta)=\sum_{k=1}^{K} x_k^*(\eta)\bigl(\mathrm{d}g_k - c_{(b)}\,\mathrm{d}p_k\bigr),
    \label{eq:envelope_grad}
\end{equation}
and for $\eta\ge\etamax$, where the objectives use $P_{\max}(\eta)=\sum_k g_k$ (Supplementary Material Sec.~S3), we have $\mathrm{d}P_{\max}=\sum_k \mathrm{d}g_k$, where $\mathrm{d}g_k=\mathrm{d}p_{k,\ell_k}$ and $\mathrm{d}p_k=\sum_n \mathrm{d}p_{kn}$ chain directly into the RCWA adjoint sensitivities of $J_k$. Non-differentiable points occur only when a port changes its assigned state label $\ell_k$, two ports have equal confidence, or $\eta$ coincides with a cumulative rate $\eta_b$. No smoothing is applied to the readout itself; smooth log-sum-exp approximations are used only when aggregating the largest deficit over a rate interval (Design~III) and the worst-case performance across the three etch biases (Supplementary Material Sec.~S3).

An etch bias changes the optical response and can therefore change the optimal readout. We model a uniform bias $\delta$ by displacing each meta-atom boundary along its local outward normal, $\boldsymbol{\gamma}_a^{(\delta)}(\phi)=\boldsymbol{\gamma}_a(\phi)+\delta\,\hat{n}_a(\phi)$ [Fig.~\ref{fig:device_design}(a), inset]. For the same nominal design, we simulate $\delta\in\{-5,0,+5\}\,\mathrm{nm}$ and determine the optimal readout independently for each variant. The resulting curves $\Pcond^{(\delta)}(\eta)$ describe performance when the readout is recalibrated for the realized geometry. We evaluate the selected rate objective for each of the three variants and optimize a smooth approximation to its worst-case performance across the biases. The bound-constrained quasi-Newton optimizer L-BFGS-B~\cite{byrd1995limited} uses adjoint gradients to update the geometry [Fig.~\ref{fig:device_design}(b)]. We verify the reported optical responses using $N=2521$ Fourier harmonics for the three-atom cell and $N=3357$ for the longer four-atom cell, maintaining comparable spatial resolution along $x$. Numerical optimization details and harmonic convergence tests are given in Supplementary Material Secs.~S2--S3.

\section{Metasurface design results}
\label{sec:results}

We first use a two-state polarization measurement to examine how the click statistics of a fixed metasurface determine the accuracy of its reported decisions. We then keep the input states and collection geometry fixed and change the range of conclusive rates for which we design the metasurface. All results are simulated, with only the transmitted orders emerging from the substrate available to the readout.

\subsection{Conclusive rate and accuracy of a fixed metasurface}
\label{sec:example}

Consider two equally likely linear polarization states,
\begin{equation}
    |\psi_{1,2}\rangle = \cos 30^\circ\,|H\rangle \pm \sin 30^\circ\,|V\rangle,
    \label{eq:s05_states}
\end{equation}
with amplitude overlap $s=|\langle\psi_1|\psi_2\rangle|=0.5$ [Fig.~\ref{fig:example}(a)]. 
The purpose of this simple example is to make the mechanism transparent: a single patterned layer with three accessible ports and unavoidable loss has an accuracy--rate curve that can be computed, compared with the limit, and optimized.
We optimize Design~I for the mean conditional success probability over $\eta\in[0.25,0.60]$. For this ensemble, an unrestricted quantum measurement can identify the state without error for conclusive rates up to $0.50$. The two outcomes of the lossless Helstrom measurement are equally reliable, so its conditional success probability remains $\PHpost=0.933$ at every rate, even with optimal post-selection.

The three collected transmission orders provide different amounts of information about the input state [Fig.~\ref{fig:example}(b)]. At the nominal geometry, the probability of a $T_0$ click is approximately $0.70$ for $|\psi_1\rangle$ and $0.005$ for $|\psi_2\rangle$. Given the equal priors, a $T_0$ click identifies state~1 with confidence $0.993$. This order alone accounts for $35.1\%$ of incident photons. The other two orders both favor state~2, with confidences of $0.912$ for $T_{+1}$ and $0.665$ for $T_{-1}$. The optimized device therefore has a simple physical interpretation. The $T_0$ order behaves like a polarizer crossed with $|\psi_2\rangle$: an ideal analyzer would transmit $|\psi_1\rangle$ with probability $0.75$ and block $|\psi_2\rangle$ completely, and $T_0$ gives $0.70$ and $0.005$. The $T_{+1}$ order plays the same role for $|\psi_2\rangle$ with lower efficiency, because a passive device cannot provide two such analyzers at full strength.

The remaining $39.7\%$ of incident photons produce no click because of reflection, total internal reflection of $T_{\pm2}$, or absorption in the film. The loss in this device is not neutral: a no-click event favors $|\psi_2\rangle$ with posterior probability $0.69$, higher than the confidence of the $T_{-1}$ order. In a heralded setting, it could serve as a fourth informative outcome. We do not use it here because, in practice, a missing click cannot be attributed to the device rather than to the source or the channel.

These probabilities explain the shape of the curve in Fig.~\ref{fig:example}(c). For $0<\eta\leq0.351$, we can draw every reported decision from $T_0$ and maintain $\Pcond=0.993$. To reach the midpoint of the design window, $\etaop=0.425$, we need decisions from a further $7.4\%$ of incident photons. Since $T_{+1}$ accounts for $22.5\%$ of incident photons, accepting approximately one-third of its clicks supplies the required decisions. The acceptance rule of Eq.~\eqref{eq:greedy_x} thus gives
\begin{equation}
    (x_{T_0},\,x_{T_{+1}},\,x_{T_{-1}})\simeq(1,\,0.33,\,0),
    \label{eq:designI_op}
\end{equation}
and $\Pcond(\etaop)=0.979$. As $\eta$ increases, the readout first accepts the remaining $T_{+1}$ clicks and then also reports state~2 for accepted $T_{-1}$ clicks. With all three orders accepted, the curve ends at $\etamax=0.603$ and $\Pcond=0.948$.

\begin{figure*}[t!]
    \centering
    \includegraphics[width=\textwidth]{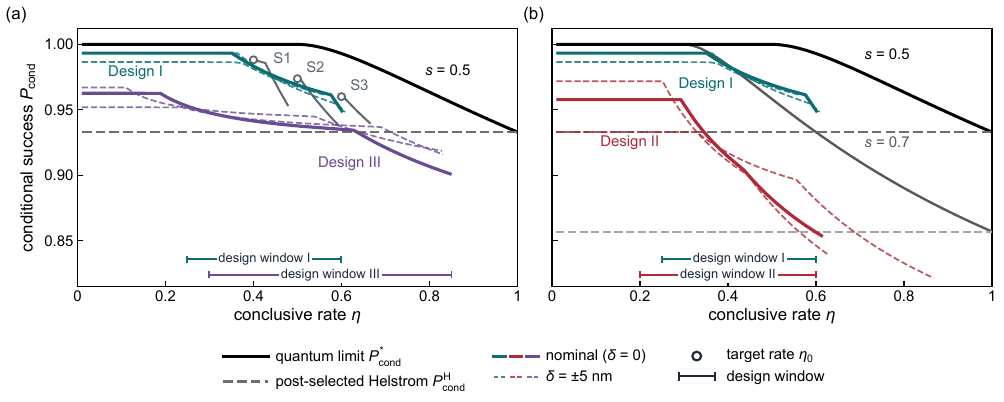}
    \caption{Simulated two-state discrimination with three-atom metasurfaces collecting $T_0$ and $T_{\pm1}$ ($L_x\times L_y=1590\times530\,\mathrm{nm}^2$, $N=2521$ Fourier harmonics).
    (a) Designs for the same input ensemble ($s=0.5$). Designs~S1--S3 are optimized at $\eta_0=0.4,\,0.5,\,0.6$, respectively (circles, each plotted from $\eta_0$ to its $\etamax$). Design~I maximizes the mean $\Pcond$ over its design window $[0.25,0.60]$, and Design~III minimizes the largest deficit from the quantum limit over its design window $[0.30,0.85]$. Horizontal bars mark the design windows.
    (b) Design~I for $s=0.5$ and Design~II for $s=0.7$ (design window $[0.20,0.60]$), each shown with the quantum limit $\Pstar(\eta)$ (solid black for $s=0.5$, solid gray for $s=0.7$) and post-selected Helstrom reference $\PHpost$ (dashed gray) for its own ensemble. In (a) and (b), which share the vertical axis, solid colored curves show nominal designs ($\delta=0$) and thin dashed curves of matching color show the recalibrated $\delta=\pm5\,\mathrm{nm}$ etch biases, each drawn up to its own $\etamax$. True-scale unit-cell top views of Designs~I--III and S1--S3 are given in Supplementary Material Fig.~S3.}
    \label{fig:examples}
\end{figure*}

We can now compare uniform and selective acceptance on the same device. If we keep a fraction $0.425/0.603$ of the clicks from every detector, we also reach $\eta=0.425$, but the fraction of correct decisions remains $0.948$. Selecting clicks by their port of origin raises this fraction to $0.979$ at the same conclusive rate. This comparison involves one device at one rate and no external reference, so it isolates what the readout contributes. For orientation, the post-selected Helstrom reference is 0.933 and the quantum limit is unity at this rate.

\subsection{Designing for a target range of conclusive rates}
\label{sec:examples}

Design~I can reach any conclusive rate up to $0.603$ by changing the readout alone. Operation at higher rates requires a geometry that directs more photons into the collected orders. We therefore keep the $s=0.5$ input ensemble and the three collected orders fixed and compare metasurfaces designed for different operating conditions [Fig.~\ref{fig:examples}(a)].

If the required conclusive rate is known in advance, we can optimize the conditional success probability at that rate. Designs~S1--S3, optimized at $\eta_0=0.4$, $0.5$, and $0.6$, respectively, each achieve a higher accuracy than Design~I at their own target rate. Their curves end only a short distance above their respective target rates. Design I, optimized for the design window $[0.25, 0.60]$, gives up some accuracy at each individual rate in exchange for a curve that remains high across the interval.

For operation over $[0.30,0.85]$, we optimize Design~III by minimizing the largest deficit $\Pstar(\eta)-\Pcond(\eta)$ over the design window. The resulting geometry increases the collected transmission to $\etamax\simeq0.85$. Its accuracy is lower than that of Design~I over their common design window and falls below $\PHpost$ at the highest rates. High conditional accuracy at these rates requires both a large probability of detection and reliable state assignments across the orders that supply the additional clicks. The idealized eight-order collection scheme remains further above $\PHpost$ at high rates (Supplementary Material Sec.~S6 and Fig.~S5).

\begin{figure*}[t!]
    \centering
    \includegraphics[width=\textwidth]{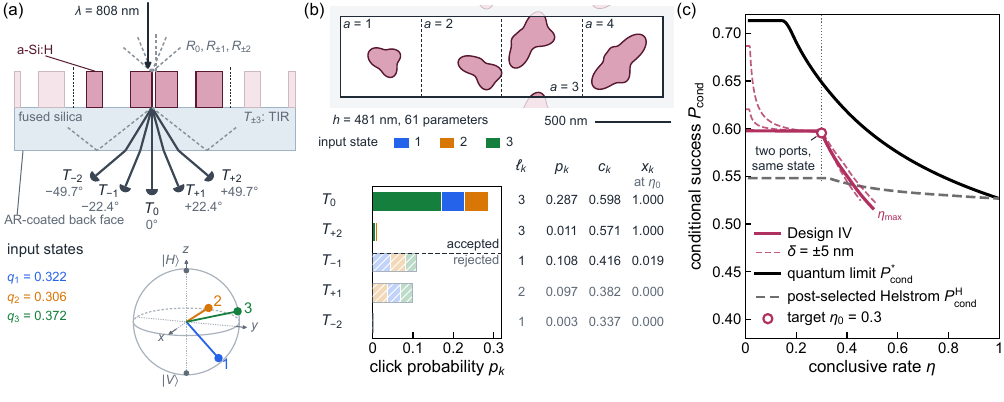}
    \caption{Simulated discrimination of three elliptical polarization states with Design~IV ($L_x\times L_y=2120\times530\,\mathrm{nm}^2$, $h=481\,\mathrm{nm}$, $N=3357$ Fourier harmonics).
    (a) Input ensemble of Eq.~\eqref{eq:asym_3state} on the Bloch sphere ($|H\rangle$ and $|V\rangle$ at the $\pm z$ poles) and side view of the collection geometry. Five detectors collect $T_0$, $T_{\pm1}$, and $T_{\pm2}$ as they emerge from the antireflection-coated exit face at $0^\circ$, $\pm22.4^\circ$, and $\pm49.7^\circ$, respectively. Reflected orders and the totally internally reflected $T_{\pm3}$ are shown in gray. Pillar widths are drawn to scale, while substrate thickness and ray lengths are schematic.
    (b) Top view of the four-atom unit cell (61 geometric parameters) and detector statistics at $\delta=0$ and $\eta_0=0.30$. Each stacked bar shows the click probability $p_k$ partitioned into the contributions $p_{kn}$ of the three inputs (colors matching the Bloch sphere), with the assigned state $\ell_k$ on the left. Ports are ordered by confidence, with accepted fractions solid above the dashed cutoff line and rejected fractions hatched below.
    (c) Conditional success probability of the device (solid plum), quantum limit $\Pstar(\eta)$ (solid black), and post-selected Helstrom reference $\PHpost(\eta)$ (dashed gray). The open circle denotes the design rate $\eta_0=0.30$. Thin dashed plum curves show the recalibrated $\delta=\pm5\,\mathrm{nm}$ etch biases, each drawn up to its own $\etamax$; the nominal curve ($\delta=0$) ends at $\etamax=0.506$.}
    \label{fig:design4}
\end{figure*}

\subsection{Dependence on the input ensemble}
\label{sec:ensemble_results}

The input ensemble determines how much improvement over the post-selected Helstrom measurement is physically possible. For two equally likely states, increasing the overlap from $s=0.5$ to $0.7$ lowers $\PHpost$ from $0.933$ to $0.857$ [Fig.~\ref{fig:examples}(b)]. The quantum limit still reaches unity at sufficiently small $\eta$, so the largest gap between the two benchmarks more than doubles. To examine how much of this gap a metasurface can use, we reduce the angle in Eq.~\eqref{eq:s05_states} from $30^\circ$ to $22.8^\circ$ and optimize Design~II for the mean $\Pcond$ over $[0.20,0.60]$. As in Design~I, $T_0$ and $T_{+1}$ give the most reliable identifications. At the midpoint $\etaop=0.40$, Design~II reaches $\Pcond=0.914$. A more strongly overlapping pair leaves more room between the two benchmarks, and the device sits further above the reference and further below the quantum limit than Design~I does for $s=0.5$.

For three distinct pure polarization states, any two span the two-dimensional polarization space. A port that suppresses both competing states would therefore suppress the third state as well, making error-free identification impossible even if some trials are left inconclusive. Selective acceptance can still improve accuracy if some outcomes identify a state more reliably than those of the Helstrom measurement. Figure~\ref{fig:design4}(a) shows the three elliptical input polarizations we consider. In the $\{|H\rangle,|V\rangle\}$ basis, their prior probabilities $q_n$ and Bloch vectors $\vec r_n=(\langle\sigma_x\rangle,\langle\sigma_y\rangle,\langle\sigma_z\rangle)$ are, to three decimal places (Supplementary Material Table~S1),
\begin{equation}
    \begin{aligned}
        q_1 &= 0.322, & \vec r_1 &= (0.327,\,0.765,\,-0.555), \\
        q_2 &= 0.306, & \vec r_2 &= (0.582,\,0.658,\,0.477), \\
        q_3 &= 0.372, & \vec r_3 &= (-0.232,\,0.944,\,0.233).
    \end{aligned}
    \label{eq:asym_3state}
\end{equation}

We design the four-atom metasurface (Design~IV) for $\eta_0=0.30$, with five transmitted orders available to the readout. At this rate it reaches $\Pcond=0.595$, compared with $0.548$ for the post-selected Helstrom measurement [Fig.~\ref{fig:design4}(c)]. Supplementary Material Sec.~S6 compares idealized eight-order collection. To understand how the four-atom design uses the additional ports, we examine the state assignments at the target rate.

The readout assigns both $T_0$ and $T_{+2}$ to state~3 and accepts every click in these orders [Fig.~\ref{fig:design4}(b)]. Their click probabilities are $0.287$ and $0.011$ per incident photon, with confidences of $0.598$ and $0.571$, respectively. Together they account for about $99\%$ of the reported decisions. The readout also accepts about $2\%$ of the $T_{-1}$ clicks as state~1. Neither of the other two ports is accepted, so no decision reports state~2 at this operating point. The ensemble-averaged accuracy at this rate is therefore determined almost entirely by the reliability of the state~3 assignments. As the readout admits clicks from the less selective ports, the nominal curve crosses below the Helstrom reference before reaching $\etamax=0.506$.

The symmetric trine provides a case in which changing the optical measurement offers no gain over the reference. Its three equally likely linear polarizations are
\begin{equation}
    |\psi_n\rangle=\cos[(n-1)\,60^\circ]\,|H\rangle
    +\sin[(n-1)\,60^\circ]\,|V\rangle,
    \label{eq:trine_states}
\end{equation}
with $n=1,2,3$. The cyclic symmetry gives each Helstrom outcome the same confidence of $2/3$, which is also the maximum confidence of any outcome for this ensemble~\cite{andersson2002minimum,croke2006maximum}. It follows that $\Pstar(\eta)=\PHpost(\eta)=2/3$ for every $0<\eta\leq1$. A four-atom control design ($h=550\,\mathrm{nm}$) with the same five collected orders reaches $\Pcond=0.622$ at its target $\eta_0=0.80$, with a nominal $\etamax=0.886$. Its curve stays below $2/3$ at every accessible rate for all three tested etch biases.

\subsection{Sensitivity to etch bias and material absorption}
\label{sec:robustness}

An etch bias changes both the probability of a click and the confidence with which it identifies an input state. We evaluate its effect by recalculating the optimal readout for each simulated geometry. For designs optimized only at the nominal geometry, the perturbed port responses can lose enough polarization selectivity for $\Pcond$ to fall below the Helstrom reference even after recalibration. Including the three biases in the geometry optimization gives up some nominal accuracy but preserves the gain over $\PHpost$ at $\delta=\pm5\,\mathrm{nm}$ [Figs.~\ref{fig:examples} and~\ref{fig:design4}]. For Design~I at $\etaop=0.425$, $\Pcond$ is $0.979$ at the nominal geometry and at least $0.977$ across the three biases. Robustness is evaluated here with the readout recalibrated for each realized geometry, as it would be after fabrication. An etch bias can also substantially shift $\etamax$: for the taller, resonant Design~II ($h=748\,\mathrm{nm}$), a $-5\,\mathrm{nm}$ boundary shift detunes reflection and higher-order diffraction into $T_{\pm2}$, reducing those combined losses from $30.1\%$ to $8.0\%$ and raising $\etamax$ from $0.615$ to $0.867$ [Fig.~\ref{fig:examples}(b)]. Because the objective evaluates only $\eta\in[0.20,0.60]$, accuracy inside the design window remains closely matched ($\Pcond(0.40)=0.911\text{--}0.917$ across the three biases), while the extra transmitted clicks enter mainly at higher rates. Supplementary Material Sec.~S5, Fig.~S4(a--c), and Table~S10 compare the nominal-only and bias-aware designs.

We also vary the extinction coefficient $\kappa$ of the $\mathrm{a\text{-}Si:H}$ film at $808\,\mathrm{nm}$, since its absorption depends on the deposition conditions and hydrogen content. We hold the geometry fixed and recalculate the readout at each $\kappa$. Over the simulated range, increasing absorption has a larger effect on the maximum conclusive rate than on the accuracy at rates that remain accessible. Fewer incident photons reach the detectors, but the most selective ports continue to provide reliable decisions, so for $\kappa\leq0.01$ absorption mainly shortens the accessible range of rates and has little effect on the decisions within it; at $\kappa=0.03$, the gain over $\PHpost$ also shrinks substantially (Supplementary Material Sec.~S5, Fig.~S4(d,e), and Table~S11). Per-detector statistics and numerical results for all designs are given in Supplementary Material Sec.~S5 and Tables~S3, S8, and S9.
\section{Conclusion}
\label{sec:conclusion}

We have developed a framework for readout-aware design of passive photonic devices for single-photon state discrimination when only a subset of the output ports is monitored. For a given input ensemble, the optical response determines how often each detector clicks and how reliably that click identifies an input state. By retaining clicks in order of confidence, we obtain the highest conditional success probability $\Pcond$ that the device can achieve at each conclusive rate up to $\etamax$. We use this curve to optimize the geometry for the intended range of operation. At each rate, the quantum limit bounds the accuracy of any measurement, while a fixed Helstrom measurement followed by optimal classical post-selection provides a reference for what can be achieved by selectively retaining its outcomes.

We illustrated this approach numerically with single-layer dielectric metasurfaces for polarization discrimination, collecting only the transmitted diffraction orders that emerge from the substrate. For two equally likely states with amplitude overlap $s=0.5$, the value of selective acceptance can be seen directly at $\eta=0.425$. Retaining the same fraction of clicks from every detector gives $\Pcond=0.948$, whereas selecting clicks according to their port confidence raises $\Pcond$ to $0.979$ on the same device. Three-state examples showed that the ensemble determines how much any device can gain: an asymmetric ensemble leaves room above the post-selected Helstrom reference, whereas for the equally likely symmetric trine every Helstrom outcome already attains the maximum possible confidence, so the reference coincides with the quantum limit at every conclusive rate.

The range of rates required by an application also guides the optical design. In our two-state example, extending operation to higher conclusive rates required a geometry that directed more photons into the collected orders, at the cost of lower accuracy over the range shared by the two designs. Including etch bias in the optimization, with the readout recalibrated for each geometry, kept the accuracy of Design~I nearly unchanged at its target rate. Over the simulated absorption range, increasing film absorption had a larger effect on $\etamax$ than on the accuracy at rates that remained accessible. The framework is most useful when the optical response is fixed after fabrication, the loss depends on the input state or the port, and the accessible ports are too few to realize an arbitrary measurement. Single-layer metasurfaces are a typical case, and fixed waveguide circuits with nonuniform loss are another. A device with few ports can meet the quantum curve at isolated rates, but following it over a range requires more vertices; how the remaining gap depends on the number of ports and on the loss is an open question.

A lossy discriminator is characterized by a curve, not a number. We therefore recommend reporting the conditional success probability as a function of the conclusive rate, together with the maximum rate set by loss and the quantum limit at each rate. The same viewpoint applies to any device whose use can be adjusted after fabrication: the quantity to optimize is its performance under the best usage policy, over the range of operating points that matter.
\begin{acknowledgments}
We acknowledge support from the Natural Sciences and Engineering Research Council of Canada (NSERC) [RGPIN-2023-03630], the Minist\`ere de l'\'Economie, de l'Innovation et de l'\'Energie (MEIE) of Qu\'ebec, and Fonds de recherche du Qu\'ebec - Nature et technologie (FRQNT) [\'Etablissement de la rel\`eve professorale, 344951].
This research was undertaken, in part, thanks to funding from the Canada Research Chairs Program (CRC-2024-00338). 
A. S. is partially supported by the Advanced Materials Academy, an NSERC CREATE program. L. D. was partially supported by the FRQNT Bourses de recherche postdoctorale (B3X).
This work benefited from the research communities fostered by the Institut transdisciplinaire d'information quantique (INTRIQ) and the Regroupement qu\'eb\'ecois sur les mat\'eriaux de pointe (RQMP), both part of the FRQNT Regroupements strat\'egiques program.
Computations were performed, in part, on the digital research infrastructure provided by the Digital Research Alliance of Canada. 
Large language models were used as assistive tools in this work: Claude Opus 5.5 (Anthropic) was used to assist in writing the numerical simulation and optimization code, and Gemini 4 Neon (Google), Claude Fable 5.2 (Anthropic), and GPT 6.2 Astra (OpenAI) were used to assist in writing and editing the manuscript. All code, numerical verification tests, electromagnetic simulations, figures, and manuscript text were reviewed and validated by the authors, who take full responsibility for the accuracy and integrity of the work.
\end{acknowledgments}

\appendix

\section{Optimal acceptance rule for a fixed device}
\label{app:knapsack}

To prove that Eq.~\eqref{eq:greedy_x} solves the linear program in Eq.~\eqref{eq:knapsack_lp}, note first that assigning $\ell_k = \arg\max_n p_{kn}$ is optimal for every choice of $\{x_k\}$: a click at detector $k$ reported as state $n$ is correct with probability $p_{kn}/p_k \le c_k$, so reassigning any click away from $\ell_k$ cannot raise correct decisions.

\begin{figure}[tbp]
    \centering
    \includegraphics[width=0.95\columnwidth]{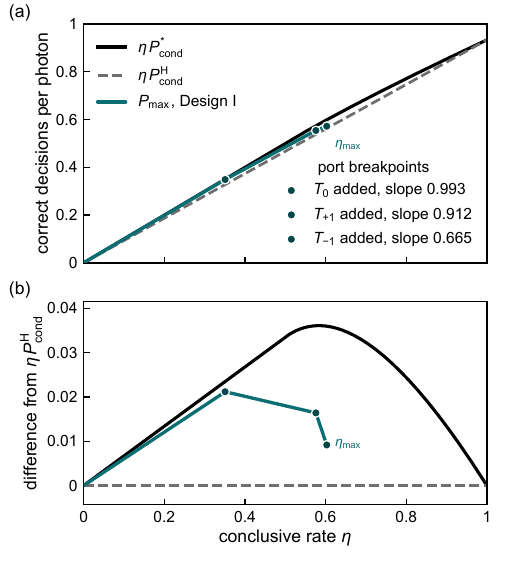}
    \caption{Maximized joint probability of a correct decision per incident photon, $P_{\max}(\eta)$, for a fixed device under optimal selective acceptance (simulated Design~I at $\delta = 0$, $T_0$ and $T_{\pm 1}$ detected; $s = 0.5$, equal priors). (a) $P_{\max}(\eta)$. Dots mark port breakpoints in order of decreasing confidence; segment slopes equal the boundary detector confidence. Solid black: quantum limit $\eta\Pstar(\eta)$; dashed gray: post-selected Helstrom reference $\eta\,\PHpost(\eta)$. (b) The same three curves after subtracting the reference $\eta\,\PHpost(\eta)$, which separates the device polygon from the two benchmarks.}
    \label{fig:joint_success}
\end{figure}

For active detectors ($p_k > 0$), substituting the accepted click probability $w_k = x_k p_k \in [0, p_k]$ recasts Eq.~\eqref{eq:knapsack_lp} as the fractional knapsack problem
\begin{equation}
    P_{\max}(\eta) = \max_{0 \le w_k \le p_k} \sum_{k=1}^{K} c_k w_k \quad \text{subject to} \quad \sum_{k=1}^{K} w_k = \eta,
\end{equation}
with Lagrange dual
\begin{equation}
    P_{\max}(\eta) = \min_{\lambda \in \mathbb{R}} \Bigl\{\lambda\eta + \sum_{k=1}^{K} p_k \max(c_k - \lambda, 0)\Bigr\}.
\end{equation}
For $\eta_{b-1} < \eta \le \eta_b$ in the confidence-sorted ordering of Sec.~\ref{sec:framework}, evaluating the primal objective with Eq.~\eqref{eq:greedy_x} gives $\sum_{j < b} g_{(j)} + c_{(b)}(\eta - \eta_{b-1})$, which equals the dual objective at $\lambda = c_{(b)}$ and confirms global optimality for that fixed optical device (unique when confidences are distinct). Plotting the maximized joint success probability $P_{\max}(\eta)$ against $\eta$ yields a concave piecewise-linear curve whose slope on $(\eta_{b-1}, \eta_b)$ is $c_{(b)}$ (Fig.~\ref{fig:joint_success}).

\section{Dual problem for the quantum limit}
\label{app:sdp}

This appendix states the dual of the semidefinite program in Eq.~\eqref{eq:sdp} and its closed-form solution for two pure states~\cite{bagan2012optimal,herzog2012optimal}. Introducing a multiplier $Z \succeq 0$ for $\sum_{n=1}^{N_s} E_n \preceq I$ and a scalar multiplier $\mu \in \mathbb{R}$ for the conclusive-rate constraint gives the Lagrangian
\begin{equation}
    \mathcal{L}(\{E_n\}, Z, \mu) = \Tr(Z) + \mu\eta + \sum_{n=1}^{N_s} \Tr\!\bigl[E_n (q_n \rho_n - Z - \mu\bar{\rho})\bigr].
\end{equation}
For $0 < \eta < 1$, choosing $E_n = (\eta/N_s) I$ yields strict feasibility with $\sum_{n=1}^{N_s} E_n \prec I$, ensuring strong duality. The dual semidefinite program is therefore
\begin{align}
    \eta\,\Pstar(\eta) = \min_{Z \succeq 0,\, \mu \in \mathbb{R}} \ & \Tr(Z) + \mu\eta \nonumber \\
    \text{subject to} \ & Z + \mu\bar{\rho} \succeq q_n \rho_n, \quad n = 1, \dots, N_s,
    \label{eq:frio_dual}
\end{align}
with complementary slackness conditions $E_n(Z + \mu\bar{\rho} - q_n \rho_n) = 0$ for every $n$ and $Z(I - \sum_{n=1}^{N_s} E_n) = 0$. Across every benchmark ensemble studied here, primal and dual numerical solutions agree to within $10^{-9}$.

For two equally likely pure states $|\psi_{1,2}\rangle = \cos\theta|H\rangle \pm \sin\theta|V\rangle$ with overlap $s = \cos 2\theta \in (0, 1)$, the quantum limit evaluates analytically to $\Pstar(\eta) = 1$ for $0 < \eta \le 1 - s$ and~\cite{bagan2012optimal,herzog2012optimal}
\begin{equation}
    \Pstar(\eta) = \frac{1}{2} + \frac{\sqrt{(1 - s)(2\eta - 1 + s)}}{2\eta}
    \label{eq:frio_two_pure}
\end{equation}
for $1 - s < \eta \le 1$, reducing to the lossless Helstrom bound $P_H = \frac{1}{2}(1 + \sqrt{1 - s^2})$ at $\eta = 1$.

\clearpage
\bibliographystyle{apsrev4-2}
\bibliography{references}

\newcount\SIpage \newcount\SInpages
\AddToHook{enddocument/afterlastpage}{%
  \pdfximage{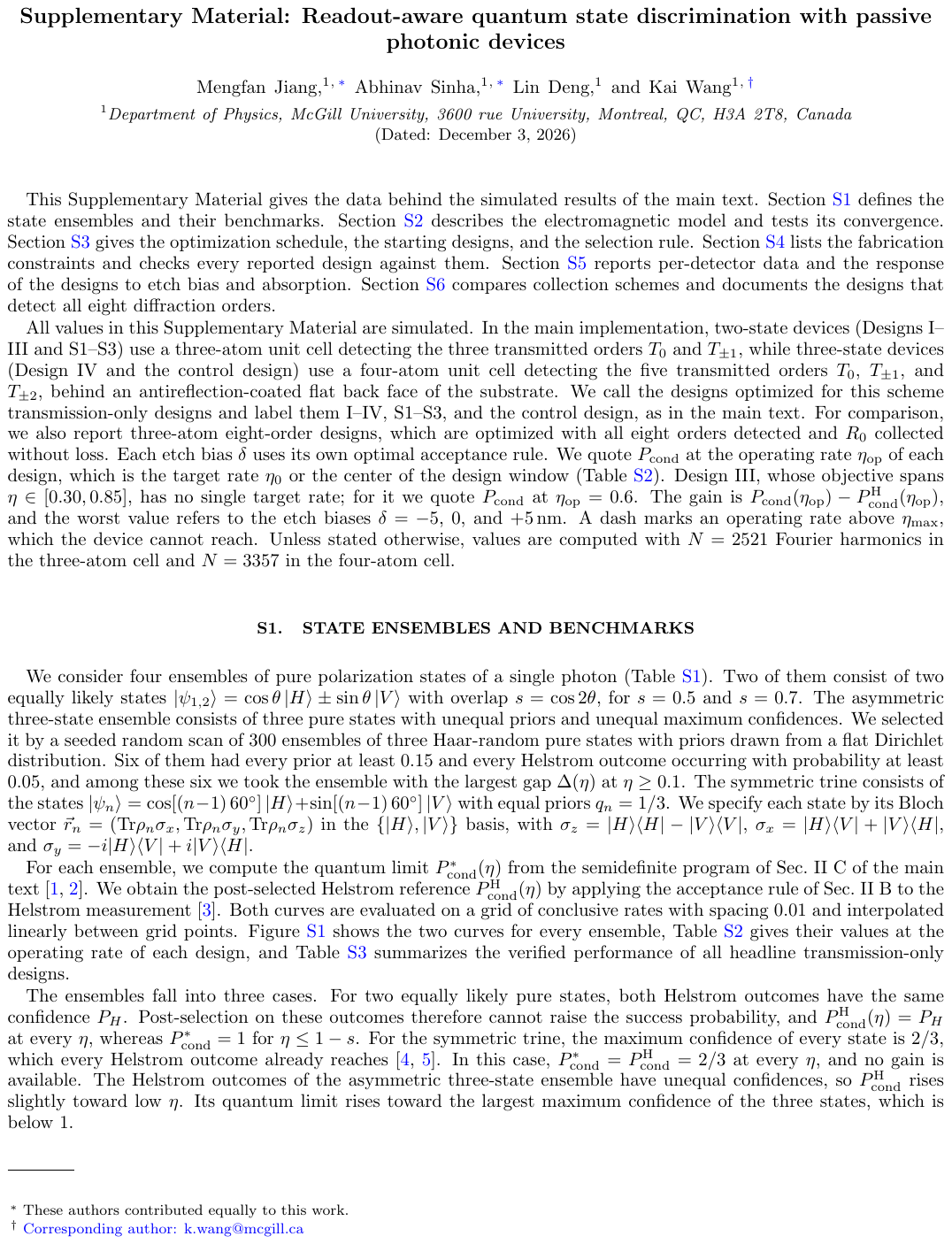}%
  \SInpages=\pdflastximagepages
  \loop
    \advance\SIpage by 1
    \shipout\vbox to 0pt{\vskip-1in\vskip-\voffset
      \hbox to 0pt{\hskip-1in\hskip-\hoffset\includegraphics[page=\the\SIpage]{supplementary.pdf}\hss}\vss}%
  \ifnum\SIpage<\SInpages\repeat}

\end{document}